%% file: AuthorVersion.tex
\documentclass[conference]{IEEEtran}
\usepackage{cite}
\usepackage{amsmath,amssymb}
\usepackage{booktabs}
\usepackage{url}
\usepackage{xcolor}
\usepackage{soul}
\usepackage{tikz}
\usetikzlibrary{shapes.geometric,arrows.meta,calc,shadows}
\usepackage{comment}

\newcommand{\tool}{ARBB}

\definecolor{arbbInk}{HTML}{1E2A3B}
\definecolor{arbbMuted}{HTML}{5A6475}
\definecolor{arbbAgH}{HTML}{3D3B8E}
\definecolor{arbbMemH}{HTML}{B86E00}
\definecolor{arbbOrH}{HTML}{0F7C74}
\definecolor{arbbAgB}{HTML}{F3F2FC}
\definecolor{arbbMemB}{HTML}{FFF7EA}
\definecolor{arbbOrB}{HTML}{E9F5F3}
\definecolor{arbbK}{HTML}{2F80ED}
\definecolor{arbbM}{HTML}{8E44AD}
\definecolor{arbbR}{HTML}{E2445C}
\definecolor{arbbG}{HTML}{2E9E6A}
\definecolor{arbbBrain}{HTML}{D6336C}
\definecolor{arbbBrainL}{HTML}{F28AB0}
\definecolor{arbbSpec}{HTML}{E4E8EF}

\tikzset{
  wire/.style={draw=#1, line width=1.1pt, line cap=round, arrows={-Stealth[length=1.8mm]}},
  wire2/.style={wire=#1, arrows={Stealth[length=1.8mm]-Stealth[length=1.8mm]}},
  port/.style={circle, fill=#1, draw=white, line width=0.5pt, inner sep=0pt, minimum size=1.8mm},
  box/.style={draw=arbbOrH, fill=white, line width=0.85pt, rounded corners=0.14cm},
}
\newcommand{\arbbPanel}[5]{
  \draw[draw=#3, fill=#4, line width=0.9pt, rounded corners=0.2cm,
        drop shadow={opacity=0.18, shadow xshift=0pt, shadow yshift=-0.6mm}] (#1,2.05) rectangle (#2,8.6);
  \fill[#3, rounded corners=0.2cm] (#1,8.1) rectangle (#2,8.6);
  \fill[#3] (#1,8.1) rectangle (#2,8.3);
  \node[text=white, font=\sffamily\bfseries\small] at ({(#1+#2)/2},8.35) {#5};
}
\newcommand{\arbbAgent}[4]{
  \draw[draw=#2, fill=white, line width=0.9pt, rounded corners=0.12cm] (4.75,#1-0.4) rectangle (7.0,#1+0.4);
  \fill[#2] (5.12,#1) circle (0.27);
  \node[text=white, font=\sffamily\bfseries\normalsize] at (5.12,#1) {#3};
  \node[anchor=west, align=left, font=\sffamily\scriptsize, text=arbbInk, inner sep=0pt]
    at (5.5,#1) {\textbf{#4}\\agent};
}
\newcommand{\arbbSlot}[3]{
  \draw[draw=#2, fill=#2!10, line width=0.85pt, rounded corners=0.12cm] (8.6,#1-0.36) rectangle (11.6,#1+0.36);
  \draw[draw=#2, fill=white, line width=0.85pt] (8.95,#1) circle (0.2);
  \node[anchor=west, font=\sffamily\bfseries\scriptsize, text=arbbInk, inner sep=0pt] at (9.3,#1) {#3};
}
\newcommand{\arbbChip}[5]{
  \draw[draw=#5, fill=#5!14, line width=0.6pt, rounded corners=0.15cm] (#1,#2-0.15) rectangle (#1+#3,#2+0.15);
  \node[font=\sffamily\footnotesize, text=arbbInk, inner sep=0pt] at (#1+#3/2,#2) {#4};
}

\begin{document}

\title{ARBB: A Tool for Agentic Black-Box Testing of REST APIs with Metamorphic Oracles}

\author{\IEEEauthorblockN{Shehroz Khan, Ashir Kulshreshtha, Tanwir Ahmad, and Dragos Truscan}
\IEEEauthorblockA{\AA bo Akademi University, Turku, Finland\\
email: firstname.lastname@abo.fi}}

\maketitle

\begin{abstract}
\tool{} 
(Agentic Rest Black Box) is an automated black-box testing tool for REST APIs. It derives tests from the OpenAPI specification and aims to maximize API operation coverage and fault detection. 
It employs LLM-based agents and reward-driven test generation to explore API behavior, while metamorphic relations are used to detect faults beyond HTTP server errors. 
Agent reasoning is performed asynchronously using a small, locally hosted language model, allowing test execution to proceed independently of model inference.
ARBB received the Gold API Tester and Road Runner badges at the ICSE REST League 2027 competition.\end{abstract}


\section{Introduction}

REST APIs are widely used to facilitate communication between software systems and services. 
However, testing REST APIs remains challenging for several reasons. First, API endpoints typically expose a large input space consisting of numerous combinations of request parameters, headers, payload attributes, and authentication settings, making exhaustive testing impractical. 
In addition, although REST interactions are stateless, many API functionalities rely on stateful workflows that require specific sequences of requests and system states to be executed successfully. Consequently, effective testing often requires exploring complex API call sequences rather than isolated requests\cite{Arcuri2019,Atlidakis2019, Golmohammadi2024}. 

Another challenge in REST API testing arises from dependencies among endpoints. Many operations consume resources or identifiers produced by previous API calls, making the automatic generation of valid request sequences a challenging problem \cite{Atlidakis2019}. In addition, effective API testing requires valid and consistent test data that satisfy constraints and relationships among domain entities. Automatically generating and maintaining such data adds to the complexity of REST API testing \cite{Golmohammadi2024}. 


REST API testing is also affected byt the test oracle problem, i.e., determining the correctness of the observed behavior when the expected outcome of a test is not explicitly known \cite{segura2018metamorphic}. This is particularly challenging in black-box testing, where the internal implementation of the system is not accessible and the API specification may not provide sufficient information to assess the correctness of a response. For instance, a successful HTTP response does not necessarily imply that the requested operation has been performed correctly.


Metamorphic testing (MT) is an approach to alleviate the test oracle problem in applications for which traditional test oracles are unavailable or expensive to construct \cite{chen1998metamorphic,segura2018metamorphic}. Instead of checking individual outputs against their expected values, MT verifies whether predefined relations, referred to as metamorphic relations (MRs), hold across multiple executions of the system. 
The effectiveness of MT depends on the identification of suitable MRs and the generation of corresponding test cases, both of which may require knowledge of the system under test.

Recent advances in large language models (LLMs) and agentic AI \cite{Wang2024} offer new opportunities for addressing some of these challenges. 
However, the computational cost of model inference and the uncertainty of model-generated outputs pose additional challenges, particularly when testing under limited time and computing resources. Furthermore, reliance on externally hosted language models may raise data confidentiality concerns when testing proprietary or security-sensitive APIs.




This paper presents \tool{}, an automated black-box testing tool for REST APIs that integrates LLM-based agents to guide test generation and metamorphic relation selection, with a multi-armed bandit policy to adapt testing strategies based on execution feedback. \tool{} separates LLM-based reasoning from test generation and execution, allowing testing to proceed independently of model inference. The use of a small, locally hosted language model limits computational requirements and avoids sharing testing data with external model providers.
\tool{} follows the REST League 2027 competition guidelines: testing is fully automated, requires only the OpenAPI specification and the target API address, interacts with the system under test solely through HTTP, and is deployable as a Docker image.

\section{Tool Description}\label{sec:overview}

\tool{} is a multi-agent system that takes as input the OpenAPI specification and the address of the API under test. As shown in Fig.~\ref{fig:overview}, it consists of three LLM agents, a shared agent memory, and an orchestrator that generates and executes all tests under a multi-armed bandit policy. A single small, locally hosted language model serves the agents, and each writes to its own slot in the memory, which the strategies of the orchestrator's request builder read and update. Two guardrails, grounding in the specification and an A/B test on the API, limit the effect of hallucinations. The LLM agents never call the API, and the orchestrator never waits for the model during testing.

\begin{figure*}[t]
\centering
\include{ARBBArchitecture}
\vspace{-2pc}
\caption{Architecture of \tool{}.}
\label{fig:overview}
\end{figure*}

In a test session, \tool{} first reads the specification and builds the list of operations, the dependency graph of producer and consumer operations, and an initial set of metamorphic relations. It assigns one task per operation to the \emph{knowledge agent} and a single task for the whole API, in the form of one prompt, to the \emph{metamorphic relation agent}. In a warm-up phase, the orchestrator calls every operation once, DELETE operations last, to collect resource ids, which later fill the path parameters of other requests. A configurable number of parallel workers then repeat the agentic loop of action selection, request to the API (the environment), observation, and reward until the time budget is exhausted.

\tool{} does not check responses against the status codes or schemas documented in the specification, since a mismatch may stem from an imprecise specification and not from a fault. Instead, it uses two test oracles. In the standard oracle of black-box API testing, a 5XX response indicates a fault. Metamorphic relations can reveal incorrect responses that are not server errors.

\subsection{Metamorphic Test Oracles}

A request that receives a 2XX response serves as the \emph{source test}. The orchestrator derives the \emph{follow-up test} from it by applying one of the 13 metamorphic relation patterns in Table~\ref{tab:mr}, taken from our previous work ARMeta~\cite{khan2026armeta}. A pattern becomes a concrete relation when it is bound to an operation and, where applicable, to one parameter. Rules derive the initial relations from the specification for all 13 patterns. A follow-up response that does not satisfy the expected relation is a violation, and so is a 5XX response, except for temporary errors such as 503. A violation indicates a suspected fault, since a pattern need not hold for every API.

\begin{table}[!t]
\caption{The metamorphic relation patterns used in \tool{}.}
\label{tab:mr}
\centering
\footnotesize
\setlength{\tabcolsep}{3pt}
\begin{tabular}{@{}lp{3.1cm}p{2.9cm}@{}}
\toprule
Pattern & Follow-up test & Expected relation \\
\midrule
Repeated read   & the same GET again & same status class and body \\
Parameter order & query parameters in a random order & same status class and body \\
Unknown parameter & one unknown query parameter added & same status class \\
Filter removal  & one optional filter removed & no fewer items \\
Larger limit    & page size doubled & no fewer items \\
Sort change     & a sort value picked at random & same set of items, judged only for lists of equal length \\
List--detail    & read one item of a returned list & 2XX \\
Create--read    & read the created resource & 2XX, with the values sent \\
Repeated PUT    & the same PUT again & same status class \\
Delete--read    & read the deleted resource & no 2XX \\
Invalid enum    & a value outside the allowed values & no 2XX \\
Unknown id      & an id that is unlikely to exist & no 2XX \\
Extra field     & one unknown body field added & same status class \\
\bottomrule
\end{tabular}
\end{table}

Since the workers run in parallel, the data may change between a source test and its follow-up test. To reduce false positives, the orchestrator stores a counter of successful write requests with the source test. It evaluates the relation only if the counter is unchanged when the follow-up response arrives, apart from the write of the relation itself. Otherwise, the result is inconclusive.

\subsection{The LLM Agents}\label{sec:agents}

All agent tasks pass through one priority queue, in which knowledge tasks precede repair tasks and the metamorphic relation task comes last.

\emph{Knowledge agent.} This agent perceives a summary of one operation, comprising its descriptions, parameters, and schemas, and returns realistic values and numeric ranges for the relevant fields. It also returns \emph{edge values}, which are well-formed but semantically wrong (for example, an impossible date), and constraints between fields, such as ``$a$ before $b$''. Constrained decoding forces the answer, which begins with a brief chain of thought, into a fixed JSON schema.

\emph{Repair agent.} After every fifth consecutive unsuccessful request to an operation without a 2XX response, the orchestrator sends this agent a report. It contains the schema, the last four such requests with their error messages, the known ids, and the three most likely producer operations. The agent returns a corrected request, which is validated by execution on the API. If it is also unsuccessful, it can enter the next report, so that the agent reflects on its own suggestion (reflection loop).

\emph{Metamorphic relation agent.} The single prompt of this agent lists the 13 patterns and the operations with their query parameters, and asks for at most 40 further relations that are meaningful for the API.

\subsection{Guardrails}
In order to deal with the potential hallucinations of the LLMs, two guardrails are used.

\emph{Grounding guardrail.} The answers of the knowledge agent and the metamorphic relation agent are checked against the specification. A proposed relation is accepted only if its operation exists and has the named parameter with a matching type. From the answer of the knowledge agent, \tool{} removes unknown fields, values of the wrong type or outside an enum, constraints on unknown fields, and all path parameters, since the orchestrator supplies the ids. The rest forms the \emph{advice} of this agent.

\emph{A/B guardrail.} Since grounded advice may still be wrong, \tool{} compares, for each operation, the 2XX rates of requests built with and without it. The advice is initially used in 30\% of the \emph{valid} and \emph{minimal} requests (Table~\ref{tab:strategies}). Once both groups contain five requests, this share rises to 85\% when the advice increases the 2XX rate by more than 5~percentage points and falls to 5\% when it decreases the rate by the same margin.

\subsection{Shared Agent Memory}

Besides the three agent slots (verified knowledge, metamorphic relation oracles, and repair actions), the shared agent memory contains two structures maintained by the orchestrator. The first is the \emph{value pool}, which stores the scalar values of all 2XX responses under their field names, and ids additionally under the name of their resource. The second is the \emph{dependency graph}, which is built by rules. Each node is an operation, and each edge leads from a producer to a consumer and is labeled with the supplied input. For every id input, the orchestrator searches for operations whose documented 2XX response contains a field with a matching name or resource name. POST operations are preferred, and the three best producers are kept for each input. An edge is strengthened when its value leads to a 2XX response and weakened after a 400, 404, or 422 response.

\subsection{The Orchestrator}\label{sec:engine}

The orchestrator is a rule-based agent that learns online from rewards.

\emph{Actions.} An \emph{action} consists of one operation and one of the seven strategies in Table~\ref{tab:strategies}. The \emph{chain} strategy serves operations that require a consistent combination of ids, such as a pet and its owner, and calls the producer operations up to three steps back.

\begin{table}[!t]
\caption{The strategies of the request builder and their usage.}
\label{tab:strategies}
\centering
\footnotesize
\setlength{\tabcolsep}{3pt}
\begin{tabular}{@{}lp{3.2cm}p{3.5cm}@{}}
\toprule
Strategy & What it sends & When it is used \\
\midrule
valid   & all required fields and some optional ones & any operation, also in the warm-up phase \\
minimal & only the required fields & any operation \\
seed    & an earlier successful request with about 30\% of its values changed & operations with a 2XX response \\
mutate  & a valid request with one or two elements removed or made invalid, also with edge values & any operation, to test robustness \\
chain   & the producers of the required ids, then the operation itself & no 2XX response yet, three consecutive unsuccessful requests, and known producers \\
repair  & the request suggested by the repair agent & in 70\% of the requests to an operation with a suggestion \\
metamorphic & a follow-up test & after a 2XX source test, always for create--read and delete--read, otherwise for a sample \\
\bottomrule
\end{tabular}
\end{table}

\emph{Reward signals.} The reward of a response measures its novelty,
\begin{equation}
R = 3F + 3C + 0.7S + 0.5T,
\end{equation}
where the binary indicators $F$ and $C$ denote a new kind of server error (5XX) and the first 2XX response of the operation. The binary indicators $S$ and $T$ denote a response structure and a status code that are new for the operation. The first two reflect the two testing goals, fault detection and operation coverage. Two 5XX errors are considered identical when their messages share at least 70\% of their words.
A response structure is the set of keys and value types of the JSON body, and a new one suggests that the server executed new code.

\emph{Bandit policy.} The policy first selects an operation. Operations without a 2XX response and operations that recently produced a reward receive a higher weight, and every operation retains a small selection probability. The \emph{chain}, \emph{repair}, and \emph{metamorphic} strategies are triggered by the conditions in Table~\ref{tab:strategies}. Otherwise, an operation without a 2XX response receives \emph{valid}, \emph{minimal}, or \emph{mutate} requests.

For an operation with a 2XX response, the choice among the \emph{valid}, \emph{minimal}, \emph{seed}, and \emph{mutate} strategies is modeled as a multi-armed bandit problem~\cite{sutton2018rl} with one arm per strategy. \tool{} maintains the average reward $\bar{R}_m$ of each strategy $m$ over all operations. It selects $m$ with a probability proportional to $\exp(4(\bar{R}_m - \bar{R}_{\max})) + 0.15$, where $\bar{R}_{\max}$ is the highest average. The exponential term is a softmax rule~\cite{sutton2018rl} that exploits the best strategies. The constant 0.15 guarantees exploration, so that no strategy is ever excluded.

\subsection{Implementation and Deployment}\label{sec:pack}

\tool{} is implemented in Python~3 and deployed as a Docker image that includes the model. It uses eight worker threads by default, matching the eight CPU cores provided by the evaluation platform, plus one thread for model inference. The model is currently Qwen2.5-Coder~1.5B~\cite{hui2024qwen25coder}, hosted through Ollama\footnote{https://github.com/ollama/ollama}, with a temperature of 0.4 and a context window of 8,192~tokens, and it can be replaced without modifying the testing approach. All constants in Section~\ref{sec:overview} were set manually during development and are identical for every API.

To protect the API under test, DELETE requests first target resources created by \tool{}, and only 1\% of them target pre-existing resources before the final 30\% of the time budget. \tool{} also adapts its request rate to the responsiveness of the API and supports automated registration and authentication. At the end of a session, it reports the covered operations, the unique 5XX errors, and a log of all requests. Metamorphic violations are listed separately for manual inspection.
\section{Results}\label{sec:results}


Table~\ref{tab:results} shows the results achieved by running \tool{} on five public reference APIs
in the REST League 2027 competition\footnote{https://seunivr.github.io/RestLeague/2027/}. Each API was ran with five independent one-hour sessions. The runs were conducted by the competition organizers on the RESTgym\footnote{https://github.com/restgym/restgym} infrastructure~\cite{RestGymPaper}, on a machine with 128 cores, 386 GB of RAM, and an Nvidia RTX 4090. RESTgym ran the tool and the API in two Docker containers, each with 8 CPU cores and 16 GB of memory. 

\tool{} successfully obtained a 2XX response from all operations of \textit{notebook-manager}, covering all 5 operations. The missing pet-clinic operation is an endpoint that the specification itself describes as always failing. Across the five APIs, \tool{} detected a total of 152.6 5XX errors, with \textit{pet-clinic} accounting for the largest number. The line and method coverage levels are relatively high reaching up to 85\% and 88\% respectively compared to branch which reached 50\%. \tool{} received the Gold API Tester and Road Runner badges.

RESTgym recorded between approximately 38,800 HTTP interactions (\emph{gestao-hospital}) and 626,500 (\emph{notebook-manager}) per one-hour session, on average. The average number of HTTP interactions across the five APIs was approximately 317,025 HTTP interactions for each one-hour session. The results also show considerable differences in the number of interactions across APIs.

The metamorphic relations add test oracles that the competition metrics do not score: they can detect wrong answers that do not cause a server error, which the 5XX oracle cannot see. For example, in local runs on \emph{pet-clinic}, the \emph{repeated read} relation reported that the same GET request can return the same nested items in a different order (such as the visits of a pet), a minor inconsistency that still needs a human check. However, follow-up tests created by the metamorphic approach contribute to increasing coverage, because they are valid but different requests from the previously generated ones. 

\begin{table}[!t]
\caption{ARBB results across five APIs, averaged over five runs. Ops: operations with a 2XX response / total operations. 5XX: unique 5XX errors. O, L, B, M: operation, line, branch and method coverage. HTTP: HTTP interactions.}
\label{tab:results}
\centering
\footnotesize
\setlength{\tabcolsep}{3.2pt}
\begin{tabular}{@{}lrrrrrrr@{}}
\toprule
API & Ops(\#) & 5XX(\#) & O(\%) & L(\%) & B(\%) & M(\%) & HTTP(\#)  \\
  
\midrule
pet-clinic       & 34/35   & 131.4 & 97 & 31 & 17 & 45 & 438,225.6 \\
flight-search    & 13/15   & 10.2  & 86 & 67 & 47 & 77 & 396,210.2 \\
gestao-hospital  & 19/20   & 3.8   & 95 & 70 & 28 & 73 & 38,821.2  \\
kafka-rest-proxy & 39.4/49 & 6.2   & 80 & 42 & 18 & 49 & 85,339.0  \\
notebook-manager & 5/5     & 1.0   & 100 & 85 & 50 & 88 & 626,527.4 \\
\midrule
Average coverage &   -     &  -    &  93 & 63 & 50 & 70 & - \\
\bottomrule
\end{tabular}
\end{table}

\section{Conclusions}

We presented the \tool{} tool which uses a multi-agent system in combination with metamorphic testing oracles and armed-bandit policy. The use of local LLMs allows the tool to be used in privacy preserving settings and reduces the token cost dependency. To mitigate the low speed of running local models while keeping the fast pace of the coordinator, the tool was designed such that the coordinator does not wait for agent decisions. In addition, guardrails are used to detect and remove halucinations, to which small language models are more prone. 
As the tool won the Rest League competition at ICSE 2027 conference, it showed promising results and potential to be applied to industrial settings. 

\section*{Acknowledgements}
This work has been been partially supported by Business Finland via the Virtual Sea Trial (VST) project, grant no. 7187/31/2023.

\bibliographystyle{unsrt2authabbrvpp}
\bibliography{refs}

\end{document}

%% file: ARBBArchitecture.tex
\resizebox{.8\textwidth}{!}{%
\begin{tikzpicture}[font=\sffamily]

\arbbPanel{2.2}{7.2}{arbbAgH}{arbbAgB}{LLM Agents}
\arbbPanel{8.4}{12.2}{arbbMemH}{arbbMemB}{Shared Agent Memory}
\arbbPanel{13.0}{19}{arbbOrH}{arbbOrB}{Orchestrator}

\begin{scope}[shift={(3.3,6.15)}]
  \shade[inner color=arbbBrainL!60, outer color=arbbAgB] (0,0) circle (1.05);
  \def\lobes{-0.36/0.52/0.30, -0.58/0.16/0.31, -0.54/-0.26/0.30, -0.26/-0.52/0.28, -0.24/0.02/0.38,
             -0.16/0.56/0.27, 0.36/0.52/0.30, 0.58/0.16/0.31, 0.54/-0.26/0.30, 0.26/-0.52/0.28,
             0.24/0.02/0.38, 0.16/0.56/0.27}
  \foreach \x/\y/\r in \lobes {\draw[arbbBrain, line width=2pt] (\x,\y) circle (\r);}
  \foreach \x/\y/\r in \lobes {\fill[arbbBrainL!45!arbbBrain] (\x,\y) circle (\r);}
  \draw[white, line width=1.4pt] (0,0.86) -- (0,-0.8);
  \foreach \s in {1,-1} {
    \begin{scope}[xscale=\s]
      \draw[white, line width=0.9pt, line cap=round]
        (0.12,0.62) .. controls (0.32,0.72) and (0.38,0.48) .. (0.58,0.5)
        (0.10,0.22) .. controls (0.30,0.36) and (0.42,0.10) .. (0.66,0.18)
        (0.14,-0.18) .. controls (0.32,-0.04) and (0.44,-0.30) .. (0.66,-0.2)
        (0.12,-0.5) .. controls (0.26,-0.38) and (0.34,-0.62) .. (0.46,-0.6);
    \end{scope}
  }
\end{scope}
\node[font=\sffamily\small, text=arbbMuted] at (3.3,4.53) {local LLM};

\arbbAgent{7.25}{arbbK}{K}{Knowledge}
\arbbAgent{6.15}{arbbM}{M}{MR}
\arbbAgent{5.05}{arbbR}{R}{Repair}
\foreach \sx/\sy/\ey/\c in {3.8/6.68/7.25/arbbK, 4.02/6.15/6.15/arbbM, 3.8/5.62/5.05/arbbR} {
  \draw[arbbBrain, line width=1.2pt] (\sx,\sy) .. controls (\sx+0.45,\sy) and (4.3,\ey) .. (4.7,\ey);
  \node[port=arbbBrain] at (\sx,\sy) {};
  \node[port=\c] at (4.7,\ey) {};
}

\arbbSlot{7.25}{arbbK}{Verified knowledge}
\arbbSlot{6.15}{arbbM}{MR oracles}
\arbbSlot{5.05}{arbbR}{Repair actions}
\arbbSlot{3.95}{arbbG}{Value pool}
\arbbSlot{2.85}{arbbG}{Dependency graph}
\draw[arbbK, line width=1.1pt] (8.86,7.25) -- (8.93,7.17) -- (9.06,7.34);
\node[font=\sffamily\bfseries\tiny, text=arbbM] at (8.95,6.15) {M};
\node[font=\sffamily\bfseries\tiny, text=arbbR] at (8.95,5.05) {R};
\node[cylinder, shape border rotate=90, aspect=0.3, minimum height=0.24cm, minimum width=0.2cm,
      inner sep=0pt, fill=arbbG!30, draw=arbbG, line width=0.6pt] at (8.95,3.95) {};
\draw[arbbG, line width=0.6pt] (8.86,2.93) -- (9.04,2.93) -- (8.95,2.77) -- cycle;
\foreach \p in {(8.86,2.93),(9.04,2.93),(8.95,2.77)} \fill[arbbG] \p circle (0.035);

\foreach \y/\c in {7.25/arbbK, 6.15/arbbM, 5.05/arbbR} {
  \draw[wire=\c] (7.06,\y) -- (8.58,\y);
  \node[port=\c] at (7.0,\y) {};
}

\draw[box] (13.2,2.25) rectangle (16.7,7.8);

\node[font=\sffamily\bfseries\scriptsize, text=arbbOrH]
  at (14.95,2.47) {Request builder};

\draw[arbbK, dashed, line width=0.5pt, rounded corners=0.1cm]
  (13.34,6.85) rectangle (16.63,7.65);

\arbbChip{13.42}{7.44}{1.40}{valid}{arbbK}
\arbbChip{14.96}{7.44}{1.55}{minimal}{arbbK}
\arbbChip{13.42}{7.06}{1.40}{seed}{arbbK}
\arbbChip{14.96}{7.06}{1.55}{mutate}{arbbK}

\arbbChip{13.42}{6.15}{1.40}{MR}{arbbM}
\arbbChip{13.42}{5.05}{1.40}{repair}{arbbR}
\arbbChip{13.42}{3.4}{1.40}{chain}{arbbG}

\draw[wire2=arbbK] (11.66,7.25) -- (13.32,7.25);
\draw[wire=arbbM] (11.66,6.15) -- (13.4,6.15);
\draw[wire=arbbR] (11.66,5.05) -- (13.4,5.05);
\draw[wire2=arbbG, rounded corners=2pt] (11.66,3.95) -- (12.5,3.95) -- (12.5,3.47) -- (13.4,3.47);
\draw[wire2=arbbG, rounded corners=2pt] (11.66,2.85) -- (12.5,2.85) -- (12.5,3.33) -- (13.4,3.33);
\foreach \y/\c in {7.25/arbbK, 6.15/arbbM, 5.05/arbbR, 3.95/arbbG, 2.85/arbbG} \node[port=\c] at (11.6,\y) {};

\begin{scope}[xshift=1.4cm]
\draw[box] (15.6,6.35) rectangle (17.3,7.8);
\foreach \i/\h in {0/0.18,1/0.34,2/0.25} \fill[arbbOrH] (15.78+\i*0.13,7.45) rectangle ++(0.09,\h);
\node[align=center, font=\sffamily\bfseries\scriptsize, text=arbbInk] at (16.45,6.82) {Bandit\\policy};
\draw[box] (15.6,2.3) rectangle (17.3,3.9);
\draw[arbbOrH, line width=1pt, -{Stealth[length=1.3mm]}] ($(15.92,3.55)+(70:0.15)$) arc (70:390:0.15);
\node[align=center, font=\sffamily\bfseries\scriptsize, text=arbbInk] at (16.5,3.0) {Reward\\signals};
\draw[wire=arbbOrH] (15.54,7.05) -- (15.33,7.05);
\node[port=arbbOrH] at (15.6,7.05) {};
\draw[wire=arbbOrH] (16.45,3.9) -- (16.45,4.92) arc (-90:90:0.13) -- (16.45,6.37);

\foreach \yy in {3.8,4.3,4.8} {
  \draw[draw=arbbInk, fill=arbbInk!10, line width=0.8pt, rounded corners=0.08cm] (18.2,\yy) rectangle (19.6,\yy+0.42);
  \fill[green!70!black] (18.38,\yy+0.21) circle (0.05);
  \fill[yellow!85!orange] (18.55,\yy+0.21) circle (0.05);
  \foreach \j in {0,1,2} \fill[arbbInk!55, rounded corners=0.02cm] (18.95+\j*0.18,\yy+0.12) rectangle ++(0.08,0.18);
}
\node[align=center, font=\sffamily\bfseries\scriptsize, text=arbbInk] at (18.9,5.85) {API under\\test};
\draw[wire=arbbInk] (15.36,5.05) -- (18.15,5.05);
\node[port=arbbInk] at (15.3,5.05) {};
\node[anchor=west, font=\sffamily\footnotesize, text=arbbMuted] at (17.6,5.4) {request};
\draw[wire=arbbInk] (18.14,4.0) .. controls (17.75,4.0) and (17.75,3.45) .. (17.33,3.45);
\node[port=arbbInk] at (18.2,4.0) {};
\node[anchor=west, font=\sffamily\footnotesize, text=arbbMuted] at (17.7,3.5) {response};

\draw[arbbInk, fill=white, line width=0.9pt] (18.3,1.55) -- (18.3,2.95) -- (19.25,2.95) -- (19.5,2.7) -- (19.5,1.55) -- cycle;
\foreach \y/\w/\c in {2.55/0.72/arbbR, 2.3/0.72/arbbMuted, 2.05/0.51/arbbMuted, 1.8/0.64/arbbMuted}
  \draw[\c, line width=1pt, line cap=round] (18.5,\y) -- ++(\w,0);
\node[font=\sffamily\bfseries\scriptsize, text=arbbInk] at (18.9,1.25) {Test results};
\draw[wire=arbbR] (17.36,2.6) -- (18.26,2.6);
\node[port=arbbR] at (17.3,2.6) {};

\end{scope}
\draw[arbbR, line width=1.1pt,
      dash pattern=on 3.5pt off 2.5pt,
      -{Stealth[length=1.8mm]}]
  (17.85,2.27) -- (17.85,1.55)
  -- (5.88,1.55) -- (5.88,4.62);
\node[draw=arbbR, fill=white, rounded corners=0.16cm, text=arbbR, font=\sffamily\bfseries\footnotesize,
      inner sep=2pt, minimum width=2.2cm] at (10.35,1.55) {reflection loop};

\draw[draw=arbbSpec!75!black, fill=arbbSpec,
      rounded corners=0.12cm]
  (2.2,0.35) rectangle (18.9,0.95);
\node[font=\sffamily\bfseries\scriptsize, text=arbbInk]
  at (10.55,0.65) {Spec model};
\draw[arbbAgH, fill=white, line width=1pt] (0.3,4.75) -- (0.3,6.25) -- (1.2,6.25) -- (1.5,5.95) -- (1.5,4.75) -- cycle;
\node[text=arbbAgH, font=\sffamily\bfseries\Large] at (0.9,5.45) {\{\,\}};
\node[align=center, font=\sffamily\bfseries\small, text=arbbInk] at (0.9,6.7) {OpenAPI\\spec};
\draw[wire=arbbAgH] (0.9,4.7) |- (2.16,0.65);
\node[port=arbbAgH] at (0.9,4.75) {};
\foreach \x in {3.3,18.5} {
  \draw[wire=gray!70, line width=0.8pt]
    (\x,1.0) -- (\x,2.02);
  \node[port=gray!70, minimum size=1.4mm]
    at (\x,0.95) {};
}
\end{tikzpicture}%
}